\documentclass[a4paper,11pt]{article}
\usepackage{pos}
\usepackage{natbib}
\usepackage{graphicx}

\title{High resolution imaging of AGN jets in the Lockman Hole using eMERLIN}

\author*[a]{Tumisang Kedidimetse}
\author[a]{Rhodri Evans}
\author[b,c]{John McKean}
\author[d]{Jack Radcliffe}

\affiliation[a]{Department of Physics and Astronomy, Botswana International University of Science and Technology,\\
  Plot 10071, Boseja Ward, Palapye, Botswana}

\affiliation[b]{Department of Physics, University of Pretoria,\\
Lynnwood Road, Hatfield, Pretoria, South Africa}

\affiliation[c]{Kapteyn Astronomical Institute, University of Groningen,\\
 Broerstraat 5, 9712 CP, Groningen, The Netherlands}

\affiliation[d]{Jodrell Bank Centre for Astrophysics, University of Manchester,\\
Oxford Road, Manchester, United Kingdom}

\emailAdd{kedidimetsetumisang@gmail.com}
\emailAdd{kt24020001@biust.ac.bw}

\abstract{The identification of compact AGN core activity in the Lockman Hole remains a challenge at low radio frequencies, where many sources appear unresolved. Understanding whether these sources host active cores requires higher-resolution observations. Here we present an intermediate–resolution L-band (1.5GHz) study of the Lockman Hole using e-MERLIN observations of Cycle 16 at $\sim$200 milliarcseconds. The Lockman Hole was previously imaged with the International LOFAR Telescope (ILT) at 150 MHz with a $\sim$300 milliarcseconds resolution, providing the deepest low-frequency view of this field. However, approximately 88\% of ILT sources remain unresolved on these scales, leaving open questions about their nature. We focus on one field and examine a radio source at RA: 10h44m41s, Dec: +57$^\circ$06$'$18.3$''$. At ILT resolution, the source shows extended structure, including jet and lobe emission, but does not reveal a compact core component. In contrast, the e-MERLIN imaging resolves a bright compact core together with extended jet-like emission. The core shows a flat spectral index and a high brightness temperature ($T_{\mathrm{B}} \sim 10^7$ K), consistent with non-thermal synchrotron emission, while the extended emission shows steeper spectra, suggesting ageing of the electron population.}

\FullConference{African Astronomical Society Annual conference 2026 (AfAS2026)\\
22nd - 27th March 2026\\
Kasane, Botswana\\}

\begin{document}
\maketitle

\section{INTRODUCTION}
The role of active galactic nuclei (AGN) in shaping the evolution of galaxies is closely related to the manner in which energy is transported by an accreting  supermassive black hole into the surrounding medium. This energy is mostly channelled into relativistic jets that emerge from the central regions and propagate across the host galaxy and beyond. As the jets interact with their surroundings, they can deposit energy and momentum into the surrounding medium, which can positively or negatively influence galaxy evolution \citep{Blandford2019}. However, connecting the compact activity of the central engine to the extended structures produced by the jet remains observationally challenging, as these components span a wide range of angular scales e.g 100pc $\sim$ kpcs and can become integrated when the available angular resolution is insufficient.

\begin{figure}
\centering
\includegraphics[width=0.5\textwidth]{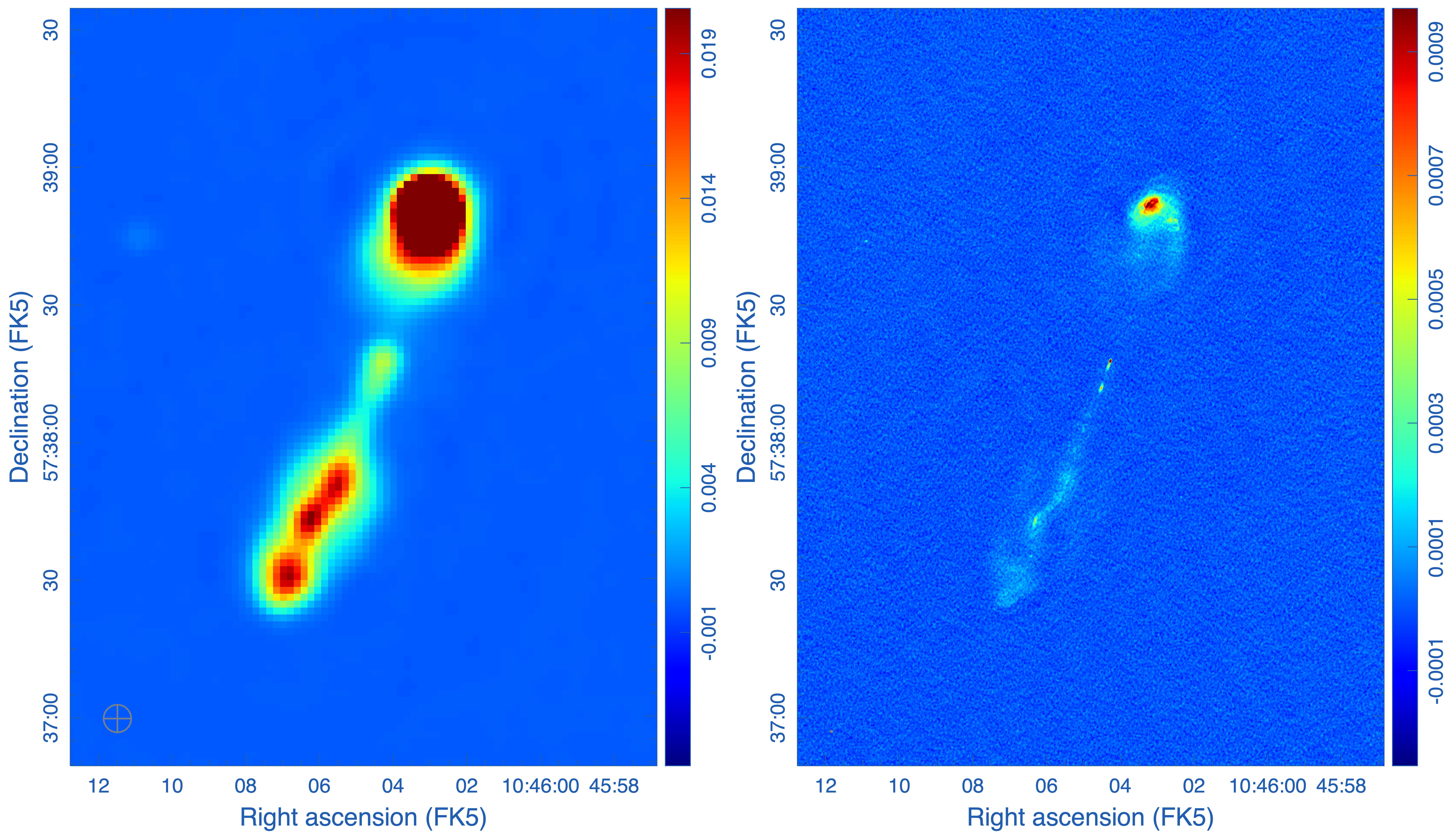}
\caption{The same radio source observed with LOFAR at 6$''$ resolution (left; \citep{Tasse_2021} and the International LOFAR Telescope at 0.3$''$ resolution (right;
\citep{Sweijen2022}), showing the additional jet and hotspot structure resolved at higher angular resolution.}
\label{fig:LOFARvsILT}
\end{figure}

Resolving the internal structure of an AGN is therefore important for tracing the evolution of jet emission from where the Super Massive Black Hole (SMBH) sits to its extended environment. Radio interferometry provides a method of tracing these structures through their synchrotron emission, but the structures that can be identified depend strongly on the angular resolution of the observations. Sources that appear compact at lower resolution may contain a central core, jet, hotspots, or extended emission that can only be separated on smaller angular scales (Fig.~\ref{fig:LOFARvsILT}). Consequently, observations at increasingly higher angular resolution are required to determine whether apparently unresolved radio sources harbour compact AGN activity and to investigate the structure through which their jets transport energy.

The Lockman Hole provides a perfect field for investigating this problem due to its low Galactic neutral hydrogen column density \citep{Lockman1986}, which enables deep observations of extragalactic radio sources. Previous observations with the International LOFAR Telescope (ILT) have revealed a population of radio sources in the field, although approximately 88\% remain unresolved at its angular resolution \citep{Sweijen2022}. This unresolved population presents an opportunity to investigate whether higher-resolution radio observations can reveal compact structures that are hidden within the ILT emission. In this context, the enhanced Multi-Element Radio Linked Interferometer Network (e-MERLIN) \citep{inproceedings} provides a complementary view of the field, with its higher angular resolution enabling more detailed investigation of compact radio emission and the morphology of candidate AGN.

In this paper, we investigate a candidate radio AGN in the Lockman Hole using high-resolution e-MERLIN observations. We compare its radio morphology with the corresponding ILT emission to examine the additional structure revealed at higher angular resolution. In particular, we investigate whether the compact central component and extended jet-like emission can be spatially resolved with e-MERLIN. By examining the source at different angular resolutions, we demonstrate how high-resolution radio imaging can reveal the internal structure of AGN jets and provide a more complete view of compact AGN activity in deep radio fields.

\section{DATA AND IMAGING}

\subsection{Observations}
\label{sec:observations}

Interferometric observations of the Lockman Hole were obtained with the
enhanced Multi-Element Radio Linked Interferometer Network (e-MERLIN) \citep{inproceedings} in the L-band at a central frequency of 1.5~GHz. The data were obtained as part of the e-MERLIN Cycle 16 survey, conducted between August 2023 and January 2024. The survey consists of  11 observation sessions (visits), with each visit containing seven pointings across the Lockman Hole field. The pipeline-calibrated measurement sets produced by the standard e-MERLIN reduction pipeline \citep{Argo_2015} were used as the starting point for the analysis.

The e-MERLIN observations provide an angular resolution of approximately 200~mas at a frequency of 1.5~GHz, enabling the investigation of compact radio structures. For comparison, International LOFAR Telescope (ILT) observations of the field at 150~MHz were used \citep{Sweijen2022}, with an angular resolution of approximately 300~mas. The difference in angular resolution provides a basis for examining the additional structure revealed by the higher-resolution e-MERLIN observations.

Initial data inspection and quality assessment were carried out using \textit{w}-stacking (\texttt{WSClean}) \citep{Offringa_2014} to create dirty images and RMS noise measurements to identify fields suitable for detailed analysis. Based on these assessments, the observation session \texttt{CY16016\_L\_G08\_20240206} was selected for further investigation. Subsequently, a field centered on
$\mathrm{RA}=10^{\mathrm{h}}45^{\mathrm{m}}06^{\mathrm{s}}$ and
$\mathrm{Dec}=+57^{\circ}05'04''$ was selected for detailed analysis due to the presence of a bright candidate AGN source.

\subsection{Recalibration and Self-Calibration}

The selected dataset mentioned in Section~\ref{sec:observations} was re-calibrated in Common Astronomical Software Applications (\texttt{CASA})\citep{TheCASATeam_2022} using modified calibration parameters to assess whether the image quality could be improved. Phase-only self-calibration was then tested on the re-calibrated data using solution intervals of \texttt{solint =}300~s, with \texttt{Darnhall} adopted as the reference antenna. The resulting images were compared with the pre-self-calibration images in terms of RMS noise and the recovery of the source morphology. Self-calibration provided limited improvement and was therefore not adopted for the final imaging.

\subsection{Imaging Optimisation}

Following the calibration tests, different weighting schemes were investigated to assess their effects on angular resolution, surface-brightness sensitivity, and image noise. \texttt{Natural}, \texttt{uniform}, and \texttt{Briggs} weighting schemes were tested, with different \texttt{Briggs} robust parameters considered. \texttt{Briggs} weighting with a robust parameter of $+1$ was adopted for the final imaging, as it provided a suitable balance between surface-brightness sensitivity and angular resolution while
maintaining low image noise (Fig.~\ref{fig:eMERLINvsILT}, left).

\begin{figure}
\centering
\includegraphics[width=0.6\textwidth]{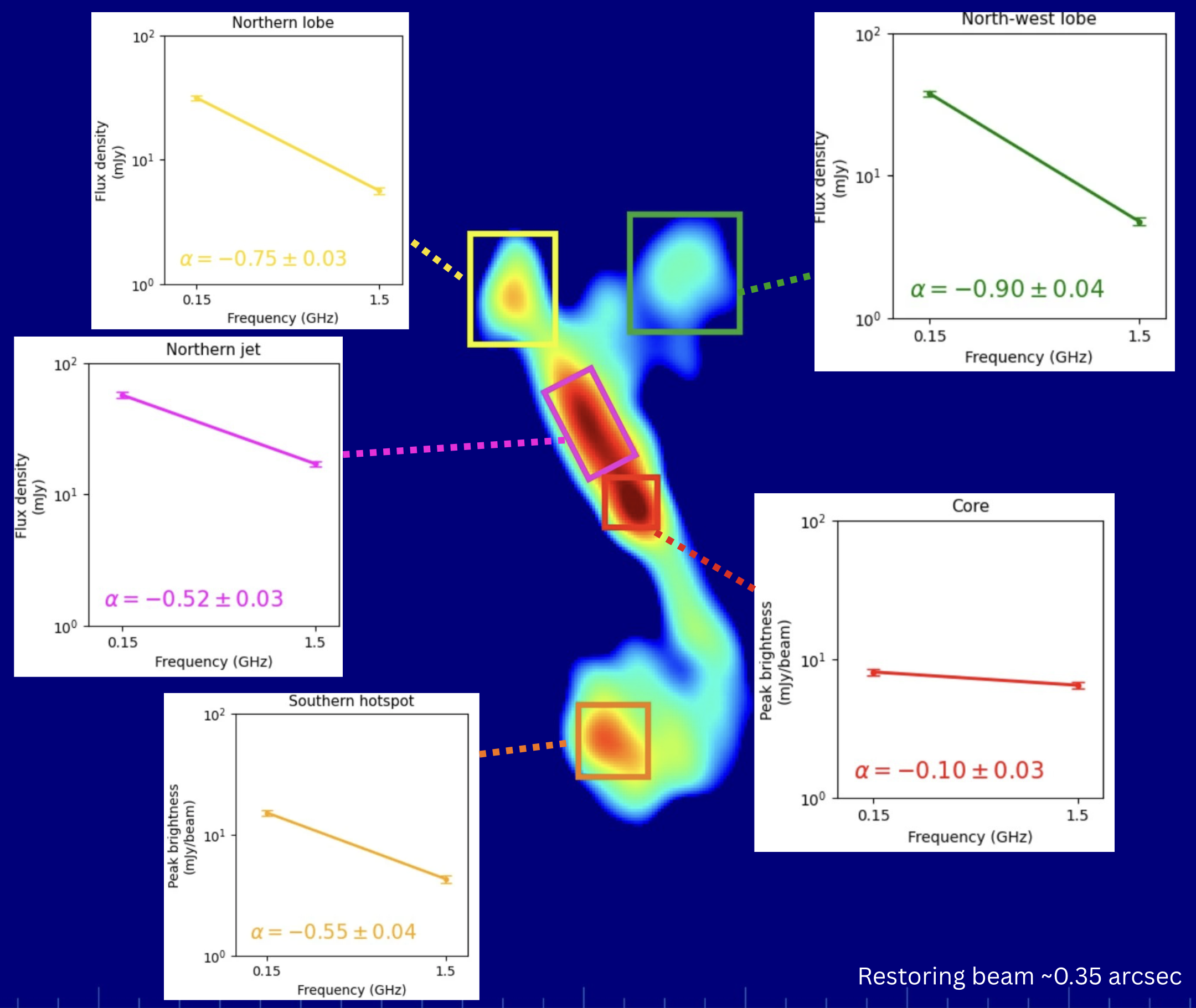}
\caption{UV-tapered e-MERLIN image of the source at a restoring beam of 0.35$''$, matched to the angular resolution of the ILT observations, with the spectral measurements and fitted spectra of the resolved core, jet, and hotspot components overlaid.}
\label{fig:emerlin_with_spectralplots}
\end{figure}

UV tapering was also applied to investigate the recovery of extended,
low-surface-brightness emission and to match the angular resolution of the ILT observations. A \texttt{uvtaper} corresponding to a restoring beam of approximately $0.35''$ was used to allow a direct comparison of the structures recovered by e-MERLIN and ILT (Fig.~\ref{fig:emerlin_with_spectralplots}).

\section{DISCUSSION}

\begin{figure}[t]
\centering
\includegraphics[width=0.7\textwidth]{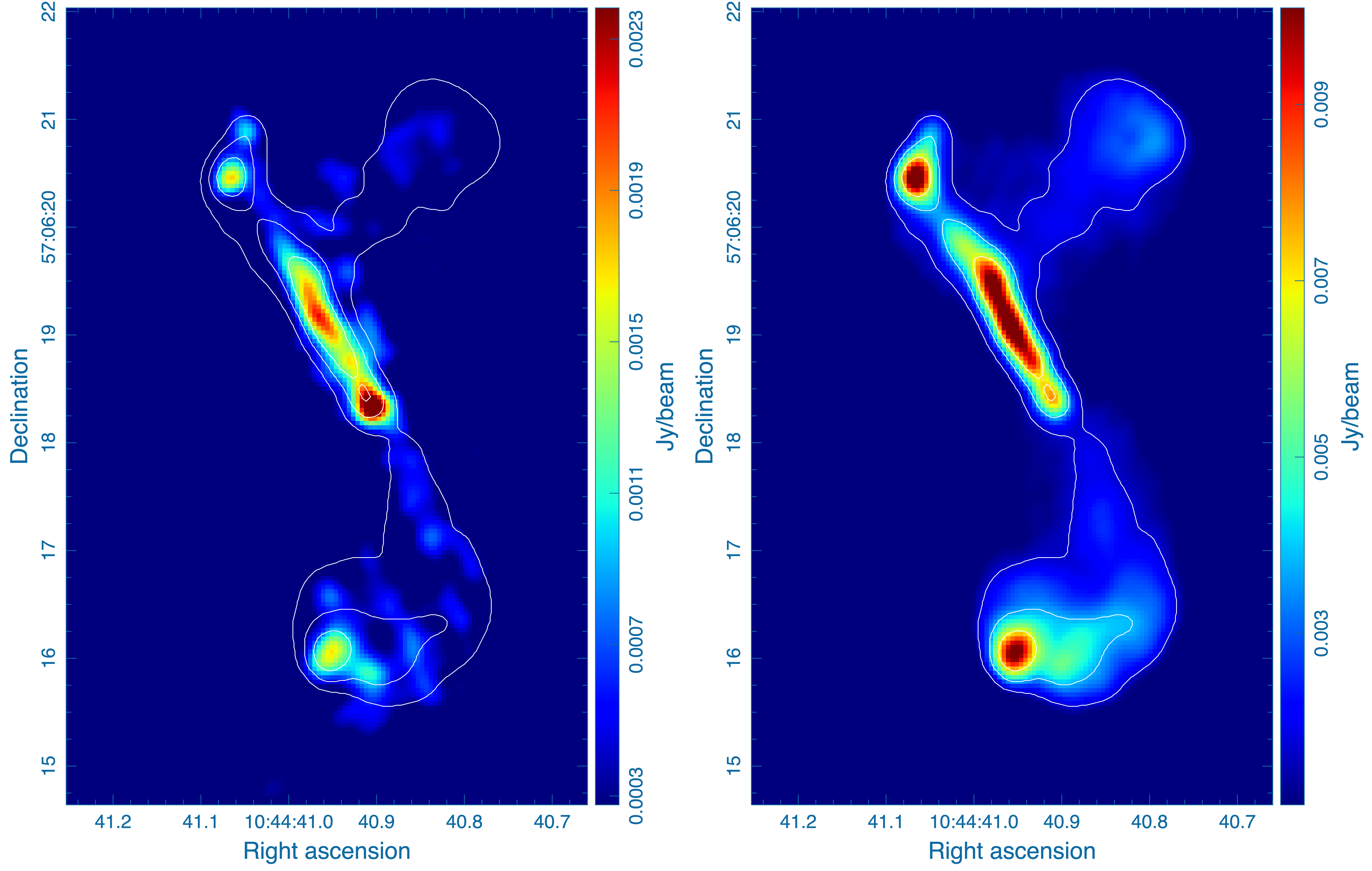}
\caption{Radio morphology of the source observed with ILT at 150~MHz (right) and e-MERLIN at 1.5~GHz (left). The ILT data were re-imaged at a resolution of approximately 0.15$''$ to facilitate comparison with the e-MERLIN image, which was produced using Briggs weighting with a robust parameter of $+1$.}
\label{fig:eMERLINvsILT}
\end{figure}

The e-MERLIN image resolves a compact core and inner jet that are less distinct
in the lower-resolution ILT image (Fig.~\ref{fig:eMERLINvsILT}). The extended
emission appears more patchy in the e-MERLIN image, likely due to incomplete
UV coverage and the reduced sensitivity to low-surface-brightness emission on
larger spatial scales. The UV-tapered e-MERLIN image recovers more extended
structure and provides a closer comparison with the ILT morphology.

\begin{table}[h]
\centering
\caption{Spectral and brightness-temperature properties of the resolved radio
components.}
\label{tab:components}
\begin{tabular}{lcc}
\hline
Component & $\alpha$ & $T_{\mathrm{B,obs}}$ (K) \\
\hline
Core              & $-0.10$       & $2.9 \times 10^{7}$ \\
Northern hotspot  & $-0.56$       & $1.1 \times 10^{7}$ \\
Southern hotspot  & $-0.55$       & $1.3 \times 10^{7}$ \\
\hline
\end{tabular}
\end{table}

The spectral indices of the resolved components distinguish the source
structure (Table~\ref{tab:components}). The core has a relatively flat
spectrum ($\alpha \approx -0.10$), while the hotspot and extended components
show steeper spectra, consistent with synchrotron emission from the jet.  Since the redshift of the source is currently
unknown, the brightness temperature is reported in the observer's frame and
no $(1+z)$ correction is applied. Following the expression used for
interferometric component brightness temperatures
\citep{Thompson2017}, the observed-frame brightness temperature is given by

\begin{equation}
T_{\mathrm{B,obs}} =
1.22 \times 10^{12}
\frac{S}
{\theta_{\mathrm{maj}}\theta_{\mathrm{min}}\nu^2}
\ \mathrm{K},
\label{eq:brightness_temperature}
\end{equation}

where $S$ is the flux density of the component in Jy,
$\theta_{\mathrm{maj}}$ and $\theta_{\mathrm{min}}$ are the major and minor
FWHM sizes in mas, respectively, and $\nu$ is the observing frequency in
GHz. The resulting observed-frame brightness temperature is of order $10^7$~K (Table~\ref{tab:components}), supporting a non-thermal AGN origin for the compact radio emission. Since the source redshift remains uncertain, this value is reported in the
observer's frame and should not be interpreted as a rest-frame physical temperature. A reliable redshift measurement would allow the intrinsic brightness temperature to be determined and would provide a stronger basis for interpreting the physical conditions in the compact component.

\section{CONCLUSIONS}

We have presented high-resolution e-MERLIN L-band observations of a candidate
radio jet in the Lockman Hole. Despite the limitations imposed by the
e-MERLIN UV coverage, the observations resolve the compact core and inner jet
and reveal distinct components within the radio structure. UV tapering to a
resolution comparable to the ILT observations allows the larger-scale
emission to be compared across the two datasets.

The resolved components show a flat spectrum in the core and steeper spectra in the jet and hotspot regions. The compact component has an observed-frame brightness
temperature of order $10^7$~K, consistent with an AGN origin. These results
provide evidence for compact AGN activity embedded within the extended radio
structure of this bright radio source.

Future work will focus on the detailed spectral and morphological analysis of
the source to determine the origin of its asymmetric extended structure and
to investigate whether it is associated with restarted jet activity or
interaction between the jet and its surrounding environment.

\renewcommand{\refname}{REFERENCES}
\bibliographystyle{JHEP}
\bibliography{references}

\end{document}